\documentclass[a4paper,12pt]{article}
\usepackage{epsfig, amsfonts, amsmath, amssymb, amsthm, pictex, verbatim, mathrsfs}
\usepackage{tensind}
\usepackage{marginnote,letltxmacro}
\usepackage[square]{natbib}
\usepackage{comment}
\usepackage{footmisc}

\theoremstyle {plain} \theoremstyle{definition}

\newcommand{\riem}{R_{\mu \nu \sigma}^{\quad \omega}}

\newcommand{\g}{g_{\mu \nu}}

\newcommand{\T}{T_{\mu \nu}}

\begin{document}

\thispagestyle{empty}

\begin{center}
\begin{Large}	
Reforging General Relativity in Spinor Form: On Roger Penrose's first paper on general relativity
\end{Large}	
\end{center}

\begin{center}
Dennis Lehmkuhl  \\ \bigskip Lichtenberg Group for History and Philosophy of Physics, \\ Institute of Philosophy, University of Bonn \\ Email: dennis.lehmkuhl@uni-bonn.de \bigskip \\ 28 December 2026

\end{center}

\begin{abstract}
I analyse Roger Penrose’s very first contribution to the general theory of relativity: the expression of the theory in the language of spinors rather than tensors, first put forward in 1959. I shall describe what motivated Penrose to approach the theory in this way, what kind of advantages he found this new language to have, how he exploited the analogy between electromagnetic and gravitational fields that the new formalism brought to the surface, and how it has fuelled many of his contributions to general relativity, particularly because of the relationship the spinor formalism has to the light-cone structure of general relativity.
\end{abstract}

\tableofcontents

\section{Introduction}\label{S:Intro}

Much has been written about the two conferences that jump-started both the renaissance of the general theory of relativity (GR) and the international community of general relativists and gravitational physicists: the 1955 conference in Berne and the 1957 conference in Chapel Hill, posthumously named GR0 and GR1.\footnote{See \citet{1955BernConferenceProceedings} and \citet{ChapelHill:1957} for the respective proceedings; and see \citet{Lalli:2020, Blumetal:2015,blum2016renaissance,blum2018gravitational,brill2018revival,blum2020renaissance,blum2020tokyo} for the role of these conferences in the renaissance of GR.} But it was the GR2 conference that took place in Royaumont near Paris in late June 1959 that saw the first appearance of one if not the most influential general relativist since Einstein: Roger Penrose, then but a month shy of his 28th birthday. He gave a trailblazing talk, recasting GR in a language that had thus far been chiefly associated with quantum mechanics (QM): the language of two-component spinors. Not only that: using the spinor formulation of GR he derived far-reaching similarities between electromagnetic and gravitational fields, an extended classification of vacuum solutions to both the Maxwell and the Einstein field equations, and new results concerning gravitational waves. 

The spinor formulation of GR would remain one of Penrose's most crucial tools during a long career that led him to become, in 2020, the first person to receive a Nobel Prize for theoretical work on GR.\footnote{One could argue that the first Nobel Prize for theoretical work on GR is Kip Thorne's 2017 prize, for he did absolutely crucial work on the theory of gravitational waves, even though the attribution states that the prize is awarded ``for decisive contributions to the LIGO detector and the observation of gravitational waves.'' See \citet{Nobel:2017}.} For Penrose proved most of his theorems on GR using its spinor formulation, derived countless results and mathematical tools on its basis, and he took it as one of the  spring-boards from which he created twistor theory. 

The purpose of this paper is to investigate how Penrose came up with the spinor formulation of GR, and what he used it for during the first three years of his having it in hand. My focus will thus be on three papers of Penrose: the detailed Annals of Physics Paper ``A spinor approach to general relativity'' that Penrose submitted 2.5 months after first presenting his said spinor approach at the Royaumont conference in June 1959, the much shorter ``General Relativity in Spinor Form'' that came out in the proceedings of the Royaumont conference two years after the Annals of Physics paper, and the beginning of Penrose's Adams Prize essay ``An Analysis of the Structure of Space-Time,'' which came out in 1965 and gives a less guarded account of what Penrose associated with, had achieved with, and still hoped of his spinor formulation of GR. In analysing all this, I will draw heavily both on hitherto unaccessible papers from the Penrose estate and on material from the Wheeler estate. The picture that emerges is that of a trailblazing young man with his very own way of thinking about GR, a way that he expected would bring to the fore aspects of spacetime structure that had been hidden by its original tensor formulation. 

Indeed, we shall see that, though he was shy to point this out in his very first paper on GR, Penrose felt from the beginning that the spinor formulation might be more than merely a mathematically equivalent alternative to the familiar tensor formulation of the theory. We shall see that from the beginning Penrose hinted at the possibility that the spinor formulation might be, in a sense to be clarified, a \emph{better}, or even \emph{deeper}, formulation of GR than its tensor formulation.  

The paper will proceed as follows. In Section \ref{S:Royaumont}, I shall describe how Penrose entered research on GR, how and why he focused on developing its spinor formulation, how it happened that his first presentation on the topic was at the world's most important conference of the field, and how it prepared the path to his first postdoc in John Wheeler's group in Princeton. Section \ref{S:InRoyaumont} will describe his experience of presenting the spinor formulation of GR at the Royaumont conference, and how he soon after submitted his trailblazing paper. This is complemented by Section \ref{S:spinor reasons}, which summarises what drew Penrose to the spinor approach in the first place. Thereafter, in Section \ref{S:spinor casting}, we shall look into the mathematical foundations of GR's spinor formulation as developed by Penrose, especially into the details of the Ricci spinor and the Weyl spinor, and how their properties and functions differ from their tensorial cousins. Section \ref{S:spinor advantages} then summarises the core advantages Penrose saw in the spinor form of GR and how they are related. Finally, Section \ref{S:spinor using} summarises what he actually \emph{did} with GR in its new form, what it allowed him to derive and understand. Here we will also see \emph{how} Penrose derived his new results, especially his improved classification of vacuum spacetimes and new results concerning types of gravitational waves ---  and how these derivations are fuelled by the fact that in its spinor form GR connects to the theorems of complex analysis and algebra, theorems unavailable to GR in its standard tensor form.

\section{Towards Royaumont}\label{S:Royaumont}

In February 1958, cosmologist Dennis Sciama took his friend Roger Penrose to a lecture in London. Penrose had just finished his PhD in  algebraic geometry. So he was at that point a pure mathematician, though he had deeply enjoyed the lectures by Bondi on GR, and by Dirac on quantum mechanics (QM),  that he had attended while a graduate student at Cambridge. And throughout his time in Cambridge, doing his PhD under the supervision first of  William Hodge and later John Todd, one of Penrose's favourite pastimes was to talk with Sciama about physics and cosmology, often on car rides to see Shakespeare plays in Stratford-upon-Avon or to London to attend this or that physics lecture together.\footnote{If not noted otherwise, the source of statements like this are more than a hundred hours of oral history interviews that I conducted with Sir Roger between July 2018 and July 2026. However, I try to give as many references to already published facts as possible.} 

The lecture Sciama and Penrose attended on that day in February 1958 was one such trip, and according to Penrose's memory it changed everything. The lecture was by David Finkelstein, who gave the paper he had just submitted to the \emph{Physical Review} the month before, \citet{Finkelstein:1958}. 
Penrose was amazed to learn that the infamous `Schwarzschild singularity', a feature of Schwarzschild's solution to the Einstein field equations since its discovery in 1915,\footnote{See \citet{Lehmkuhl:2025a} for details, also regarding the extent to which Penrose thought, already in 1958, of some of the main ideas of his 1965 singularity theorem.} could be transformed away by a mere coordinate transformation, and that it was thus not really a singularity after all.  Listening to Finkelstein give his path-breaking paper  convinced Penrose that this is what he wanted to do now that he had finished his PhD in pure maths: general relativity.\footnote{Interestingly, David Finkelstein himself decided, essentially at the very moment that he and Penrose shook hands after his lecture, that he too wanted to switch fields, namely to algebraic topology and geometry, believing that they held the key for the right foundations of quantum mechanics. In the years that followed, both Penrose and Finkelstein joked that a mystical body switch took place on that day.} 

Years later he remembered that he was aware of what he perceived as his own limitations and strengths. Having been a contemporary of Michael Atiyah, who was also a PhD student of William Hodge at the same time, Penrose believed that, in contrast to Atiyah, he was not the type of mathematician who could survey what everyone else had done, how they had done it, and then somehow do it better than all who came before. Instead, he believed, he needed his ``own, quirky way'' of thinking about GR, in the hope of discovering something new.\footnote{See Kip Thorne's interviews recorded in 1983 (Thorne uses them in \citet{Thorne:1994a}; the complete interviews are deposited at the Caltech Archives), Alan Lightman’s interview with Penrose in 1989 (\citet{penrose1989AIPinterview}),  Philip Stamp’s and Dennis Lehmkuhl’s interviews with Penrose in 2019.} 

So what could he do? He remembers that there was one thing that he felt he understood better than most people in maths and physics: spinors. He had learned about them through Dirac's quantum mechanics lectures, and immediately fell in love with them.\footnote{There is a puzzle here: Dirac did not normally include spinors in his quantum mechanics lectures, and was notorious for giving the exact same lectures year after year, based verbatim on his own `The Principles of Quantum Mechanics' book, published originally in 1930. However, in the year that Penrose attended the lectures Dirac very uncharacteristically  added two lectures on spinors. To this day, Penrose wonders whether the reason might be that Dirac's most recent PhD student, Dennis Sciama, had told the great man that there would be at least one student in the audience who was deeply interested in and puzzled by spinors. Penrose remembers that before Dirac's lectures he was mesmerised yet confused by spinors, and that after Dirac's lectures everything was clear as day in his mind. Dirac published the fourth and final edition of his book in 1958, just a few years after Penrose attended the lectures based on the book. As compared to the third edition of 1947, the new edition contained a new chapter on quantum electrodynamics. But even the word `spinor' is still absent from the book in its 1958 version, the very year when Penrose started working on using spinors in the context of GR based on what he had learned from Dirac.} Half a year after attending Finkelstein's lecture and focusing on spinors subsequently, Penrose submitted his \emph{very} first paper using spinors, to derive an effect in special relativistic kinematics; it is titled ``The apparent shape of a relativistically moving sphere,'' \citet{Penrose1959:shape}. In the same year, Penrose set himself the task of reformulating all of GR in terms of spinors, and to see whether something new and exciting could be done once the theory had been put into that form.\footnote{At the beginning of section \ref{S:spinor reasons}, I will write a bit more about why spinors may have seemed especially natural for Penrose to bet on.} 

One might well wonder why Penrose expected or even hoped that reformulating GR in terms of two-component spinors would produce something new, or even make things easier.\footnote{In the following I will often follow Penrose's wording of speaking of two-component spinors as objects whose indices $A \dots D$ run from 0 to 1, and correspondingly of four-component vectors and tensors as object whose indices $\mu, \nu \dots \sigma \rho$ run from 0 to 3. As we shall see in section \ref{S:spinor casting}, the latter are defined on a Lorentzian spacetime manifold, while the former are defined on a complex spin space.} After all, modern tensor calculus was custom-made for GR by  Gro{\ss}mann when he was collaborating with  Einstein at a time when the latter was still searching for the right gravitational field equations.\footnote{See \citet{Reich:2013}, \citet{Norton:1984}, \citet{Sauer:2015Grossmann}, and \citet{Lehmkuhl:forthOUP}.} The modern reader might think that Gro{\ss}mann's tensor calculus fits its target system like a glove. For if one assumes that the fundamental physical object that the theory describes is curved spacetime,\footnote{Despite claims to the contrary in almost every textbook on GR, this is not how Einstein himself interpreted the theory. See \citet{Lehmkuhl2014:geo, Lehmkuhl:equi, Lehmkuhl:forthOUP} for details.} and that this curved  spacetime is four-dimensional, then a mathematical language based on four-vectors that describe the motion of particles through that spacetime, a metric tensor with $4 \times 4$ components to describe the distances between spacetime points, and a $4 \times 4 \times 4 \times 4$ tensor that describes its intrinsic curvature, seem to be as good a language, or as good a tool, to describe the physics as one could hope for. The maths and the physics seem to align perfectly. At the very least, four-dimensional tensor calculus, prima facie, seems better suited to describe four-dimensional spacetimes than two-component spinors are.\footnote{In section \ref{S:spinor reasons} I will come back to this intuition, and discuss why to Penrose two-component spinor calculus likely seemed \emph{more} promising than four-dimensional tensor calculus to get to the bottom of four-dimensional spacetime.} 

So why did Penrose do it? And what was it about the spinor formulation of GR that enabled him, within a few months, to derive new results and re-derive old results of GR with such ease? And why did this young man, without having published anything on GR thus far, get to present his results at the world's most important conference of the research field he had only just entered?

\section{The Royaumont conference 1959}\label{S:InRoyaumont}

This brings us to the threshold of the Royaumont conference of June 1959, which took place just a year after Penrose made the decision to work on GR. Everybody who was or was to become anybody in GR was in Royaumont: Bergmann, Bondi, De Witt, Dirac, Jordan, Ehlers, Finkelstein, Fock, Foures-Bruhat, Goldberg, Havas, Higgs, Hlavaty, Hoffmann, Komar, Kundt, Lichnerowicz, Mercier, Misner, Newman, Papatreou, Pirani, Petrov, Sch\"ucking, Sciama, Stachel, Synge, Weber, and Wheeler, to name just the most distinguished.

And Penrose also attended, and met many of them. On Thursday, June 25, so on the fourth day of the conference, he wrote to his fiancee Joan Wedge:\footnote{Penrose Papers, Box 28, Bodleian Library, Oxford University. The archive is not yet available to the public while it is being catalogued.}

\begin{quote}
Dear Joan, \\

I'm sorry not to have written earlier, but there's hardly been a minute since I left you on Sunday (It seems ages ago). [...] The conference has been somewhat exhausting so far. Dennis managed to get himself and me on to talks during some of Mme Tonnelat's time. Otherwise I wouldn't have had the opportunity to explain my stuff. I've met: Wheeler, Synge, M\"oller, Papatreou, etc., also some contacts in Germany (Hambourg [sic!]) one of whom (Sachs) we might perhaps visit. He suggested I give a talk there. Dirac, Finkelstein, Bondi (gone now), Robinson, Trautmann, Pirani, etc., are here. Misner has brought his bride of a week or so (blond) with him. 
\end{quote}

This letter was written before Penrose's own talk, which took place on Friday, the last talk of the day at the end of a long session with five talks ahead of his. The letter also contains the answer to why Penrose got to speak at all: an intervention by his friend and mentor Dennis Sciama. Penrose remembers that the way Sciama managed to get both of them speaker slots, apparently on site, was by sacrificing half of \emph{his} slot so that Penrose could speak as well.\footnote{Interestingly, in the conference proceedings, \citet{1959RoyaumontConferenceProceedings:1962}, only Penrose is listed as a speaker. But even 60 years later Penrose is absolutely sure that both of them spoke for half of what would have been a normal talk slot, and that the slot belonged to Sciama; Penrose speculates that the reason Sciama is not listed as a speaker in the proceedings, which appeared three years after the conference, is that he did not write up his talk for the proceedings. Another slight puzzle is the reference to ``Mme Tonnelat's time'', as Jules G\'eh\'eniau was the chair of the session; Marie-Antoinette Tonnelat and Andr\'e Lichnerowicz hosted the conference and later edited its proceedings.}

After Penrose's talk, Wheeler, at the time arguably the most influential relativist in the US, even asked a question, about how what Penrose had presented related to Wheeler's and Misner's programme of seeing GR as an ``already unified field theory.''\footnote{\citet{Penrose:1962a}, p. 432.} Penrose only answered that he believed Louis Witten had looked into that,\footnote{As indeed he had, in \citet{Witten:1959b}. Unbeknownst to Penrose before the conference, Witten had also been the first to derive the spinor equivalent to the Riemann tensor; see footnote \ref{F:Witten} for details.} but in his more detailed write-up he goes beyond that, claiming that ``The point of view adopted here is nearer to that of Rainich and of Misner and Wheeler in which the electromagnetic field is obtained from the curvature of space-time alone.''\footnote{\citet{Penrose:1960a}, p. 174. Penrose does not elaborate on this in the paper, and as I hint at in the Conclusion, he would soon become a critic of rather than an adherent to this view, indeed of this research programme, by Wheeler and Misner.}

But this was not the first time that Penrose was in contact with Wheeler. Months before, on the urging of Sciama, Penrose had written to Wheeler to find whether there was a chance for him to get a position in Princeton, in what was clearly at the time already a thriving GR group. Wheeler answered on 22 March 1959:\footnote{Penrose Papers, Box PB38J.}

\begin{quote}
Dear Mr. Penrose, 

I am interested in the sort of thing you are doing and still more interested in seeing how to apply your new methods to get more insight into the predictions of general relativity. You probably know the papers of Geheniau, Debever, Pirani, Petrov, Komar and Kundt on the invariants of the Riemann curvature tensor and how they relate to the analysis of gravitational radiation. Apart from the fact that part of this work is wrong, there is much more that needs doing along this line. Your methods should be most helpful here. [...] I do hope you can get one of the NATO fellowships to come here as that would appear to solve everything.

\end{quote}

Though the tone is rather formal, Wheeler also went to the trouble of sending a telegram on 23 March to make Penrose aware in time that he should apply to the NATO fellowship before the March 30 deadline; but the letter also cautioned Penrose that there was a chance of ``only one in four'' that a position as instructor at Princeton, independent of the NATO fellowship, would be possible, and Wheeler also gave Penrose details of other US universities he could apply to. The letter, which contained a copy of the telegram, also told Penrose that Wheeler would be  at the Royaumont conference in Paris in June, and asked whether Penrose would be there as well.

So Penrose must have known that a lot was riding on his talk at the Royaumont conference. Wheeler's July 4 1959 notebook entry notes: ``\emph{Penrose} spoke on spinor way to get Einstein + Maxwell eqns.''\footnote{Wheeler's July 4 1959 notebook entry, see Relativity Notebook 7, p. 47, APS Series V of the John A. Wheeler Papers, American Philosophical Society Archive. Note that this is dated a week after the talk actually took place.} Two months after meeting at the conference Wheeler writes much more warmly:\footnote{John A. Wheeler to Roger Penrose 20 August 1959, Penrose Archive, Box PB38J. It stands out somewhat that the letter from before the Royaumont conference is addressed to `Mr. Penrose' and the one from after to `Dr. Penrose' even though Penrose had already obtained his PhD two years earlier; but of course one could easily over-interpret this difference.}

\begin{quote}
Dear Dr. Penrose,

It was a great pleasure to meet you, also to hear your excellent report at Royaumont. I was so pleased to learn from Mrs Wheeler that the girl you were to marry is the fine and interesting girl we had ourselves earlier met in London.

 I enclose some correspondence about a problem that troubles me greatly and about which it is conceivable some idea may occur to you. I look forward to talking with you about many other problems in the fall. 
\end{quote} 

It is not clear what attached correspondence concerning which problem Wheeler refers to in the letter, but the girl Wheeler mentions is of course Joan Wedge, who became Joan Penrose  in the summer of 1959. The Penroses must have moved to Princeton in September or October of 1959, for on 20 October Penrose gave a talk in Princeton entitled ``Spinors: Some Applications to General Relativity''.\footnote{As noted in John Wheeler's Relativity Notebook V, p. 133. John A. Wheeler Papers, APS Series V, American Philosophical Society Archive.} It is likely that he submitted his spinor paper to \emph{Annals of Physics} right before leaving the UK or soon after arriving in Princeton; they received it on 16 September 1959.\footnote{As the publisher of \emph{Annals of Physics} at the time was Academic Press Inc. in New York City, it seems not unlikely that Penrose submitted it after the move to save  unnecessary delay (and costs) by sending it from the UK to the US.} The paper eventually was accepted  on 19 January  1960, and came out in June 1960, though Penrose probably submitted the corrected proofs before the end of the  winter.\footnote{This assessment is based on Sir Roger describing a strong memory stomping through the Princeton snow to reach the mailbox to send off the paper.}

Four months from reception of the paper to its acceptance was much slower than was usual for  Annals of Physics then, as becomes clear from the extremely apologetic letter that the assistant editor Herman Feshbach sent to Penrose on 19 January 1960, writing, after accepting the paper:\footnote{Penrose Archive, Box PB28. This followed a letter from 3 December 1959 in which Feshbach on which he first apologised for the slowness of the refereeing process (also Penrose Archive, Box PB28.}

\begin{quote}
Needless to say, we are very unhappy about the delay in accepting your paper. This was the first time we used this particular referee and so you were the innocent victim of our growing pains. Usually we are about a few days to a few weeks getting a paper refereed and accepted, or rejected, as the case may be. I hope that you will forgive us and send us papers in the future.
\end{quote}

But enough of remembering the good old times when four months of refereeing was an unheard of burden for the author who had submitted the paper. Let us now come to the crucial question of what drew Penrose to spinors, and what made him stick with them as the royal road to the core of GR. 

\section{Why spinors?}\label{S:spinor reasons}

As noted in the Introduction, Penrose has repeatedly stated that after  attending David Finkelstein's talk and deciding that he would switch his research focus to GR, he needed to approach the theory in his own ``quirky'' way, a way not yet followed by others. He had been fascinated and instinctively drawn to spinors since first understanding them through Dirac's lectures, and it occurred to him that GR could be reformulated in terms of spinors.

Penrose's PhD thesis, which he submitted in September 1956, is on generalising tensor calculus, and it could well have been clear to Penrose then that spinors are similar mathematical objects, if only to the extent that cats and tigers are similar mammals. Furthermore, Dirac's theory of the electron  as presented in Chapter XI of Dirac's quantum mechanics book uses the four-spinor $\psi$ to represent the electron field wave function. Dirac's book is clearly  directed more at physicists than at mathematicians, and so he never speaks of his electron wave function $\psi$ as a spinor; but it seems likely that the mathematician Penrose would have wondered what kind of mathematical object Dirac's four-component $\psi$ corresponds to.\footnote{Dirac published a new edition of his book in 1958, signing the preface as written on 11 May 1957. Thus, he might well have worked on the new edition while Penrose was attending his lectures. And yet, the two lectures on spinors that Penrose so vividly remembers as life-changing are nowhere to be found in the new edition: the ``main change is that the chapter on quantum electrodynamics has been written'' (\citet{Dirac:1958}, p. vi), so Chapter XII. For a detailed comparison of the different editions of Dirac's book see \citet{Brown:2006}.} 
However, in a 1936 paper, that Penrose would later cite in his 1960 spinor paper, Dirac is explicit that he aims to employ ``spinor notation, following van der Waerden and Laporte and Uhlenbeck'' (\citet{Dirac:1936}, p. 449). He even uses 2-component spinors, the very type of object that in 1958 Penrose would use to reformulate GR, though Dirac only employs them in the context of special relativistic wave equations. \citet{Penrose:1960a} would later cite Infeld's and van der Waerden's 1933 paper whose German title translates to ``The wave equation of the electron and the general theory of relativity,'' constructing an explicit link between spinors and GR. Though it is unlikely that Penrose read the paper given that it was in German, Sciama might well have told him of the title and that it introduces what  Infeld and van der Waerden call ``mixed quantities'' that connect the spacetime indices and spinor indices (see section \ref{S:spinor casting}). Penrose would give these objects the same name in his paper, and even use a $\sigma$ with one tensor and two spinor indices to represent this mathematical object, just like Infeld and van der Waerden. To this day, Penrose clearly remembers trying his luck with Corson's 1953 book ``Tensors, Spinors, and Relativistic Wave equations,'' which already in its title connects Penrose's PhD topic with Spinors and Dirac's wave equation --- but he remembers equally clearly that he could not make heads nor tails of it. In his desperation, he reports, he turned to Sciama, and soon after Dirac delivered the two game-changing lectures on spinors already reported on. Finally, in 1958, the very year that Penrose turned his mind to GR, Werner Heisenberg made world-wide headlines with his claims of having found a grand unified field theory of all known interactions based on a non-linear spinor equation.\footnote{See \citet{Blum:2019} for details.} There is even a German Newspaper article on this in the Penrose Archive, though when asked 70 years later he did not remember having heard of Heisenberg's spinor unified field theory at the time. 

Still, none of this quite explains why Penrose found the project of a spinor formulation of GR sufficiently promising to put months of work into it, especially given that, as hinted at in the introduction, four-component tensors might seem a more natural choice to represent four-dimensional spacetime than two-component spinors. But there is one aspect of Penrose's two-component spinors that I have not yet mentioned, and that was most crucial to Penrose: they have complex components. And of course, that means that a four-component one-index vector (with real components) and a two-component one-index spinor (with complex components) have the same number of independent components... we just go from $4$ components to $2 \times 2$ components when we go from the standard tensor formulation to Penrose's spinor formulation of GR. But Penrose had been fascinated by complex numbers and complex geometry since his childhood, and so the idea of a formulation of GR that involves complex numbers held its own magic to him. Equally importantly for a mathematician, the two-component spinor formulation thereby, even at its outset, thus held the possibility of using theorems from complex algebra and analysis that are unavailable in the  traditional tensor formulation of GR.\footnote{In section \ref{S:spinor using}, we shall see how fruitfully Penrose turned this possibility into reality once he had translated GR into the the language of two-component spinors.} 

But even this only explains why Penrose \emph{tried out} a formulation of GR in terms of spinors; it does not explain why he \emph{stuck to it}, and why the formulation was so enormously successful. In more detailed interviews, he emphasised that what convinced him that he was on the right track was a particular realisation about the spinor equivalent of the Weyl tensor. 

The Weyl tensor $C_{abcd}$ has its own curious history. It is entirely absent from Einstein's original formulation of GR in \citet{Einstein:1915i, Einstein:1916e}; indeed it was first defined by Hermann Weyl in the context of Weyl's \citeyear{Weyl:1918} generalisation of pseudo-Riemannian geometry in which he shows how both the Ricci tensor and the Weyl tensor form separate parts of the Riemann tensor.\footnote{This result holds very generally, for pseudo-Riemannian geometry, Weyl geometry, and affine geometry, in arbitrary dimension from dimension 4 upwards.} And though \citet{Einstein:1921e} first terms it ``the Weyl tensor,'' a detailed investigation of its properties and interpretation remains curiously absent during the first decades of GR. This changed rapidly at the beginning of the renaissance of GR, when many workers focused on the Weyl tensor so as to understand the vacuum solutions of the Einstein field equations, and of gravitational waves in particular. 

The Weyl tensor $C_{abcd}$ is  in a sense just as complicated as the Riemann tensor of which it is the trace-free part; like the Riemann tensor it has the symmetries i.) $C_{abcd} = -C_{bacd}$; ii.) $C_{[abc]d} = 0$;\footnote{As is standard, here and in the following I use square brackets  around indices to signify antisymmetrization, and I use curly brackets  for symmetrization of indices.} and, if the metric tensor and the affine connection in terms of which $C_{abcd}$ is defined are compatible, as they are in pseudo-Riemannian geometry, $C_{abcd} = -C_{abdc}$. In other words, just as with the Riemann tensor, some indices can be permuted with another and others not, and even if there is such a symmetry between two indices it is still the case that the result of such a flip changes the sign of the Weyl tensor.

In contrast, its spinor counterpart, which Penrose sometimes calls the Weyl spinor and sometimes \emph{the} gravitational spinor (more on that in Section \ref{S:spinor casting}), is \emph{completely symmetric in all its indices}. Reading the part of Penrose's spinor paper in which he first points this out, one cannot help but feel the intense joy and excitement he must have felt when making this discovery, a discovery from which many of the derivations he would go on to achieve using the spinor formulation would flow:\footnote{The emphasis in the first sentence is on the word `only', which becomes particularly clear from the quote from \citet{Penrose:1967a}, p. 143, further below. }

\begin{quote}
It is a remarkable and perhaps significant fact, that only for a manifold with the apparently arbitrary $+---$ signature of our space-time, and which satisfies the Einstein equations for empty space, can its curvature be characterized by so natural an object as a totally symmetric four-index spinor.\footnote{\citet{Penrose:1960a}, p. 178. Penrose's joy and amazement about this is still visible in oral history interviews 65 years later. } 
\end{quote}
 
The impression that Penrose believed he had found something crucial here is further strengthened by comparing the published text with the handwritten manuscript of the paper.\footnote{Penrose Papers, Box PB29F. The manuscript has only become available recently when Sir Roger retrieved two boxes from the attic of his former home in Stanmore near London, where the boxes had laid untouched for more than forty years.} The manuscript is incredibly cleanly written with only a few deletions, insertions and replacements, and overall corresponds very closely to the published version. But when it comes to the above paragraph, where Penrose writes ``its curvature be characterized by so natural an object,'' the manuscript instead says ``simple'' ... and right below this word, in faint pencil there is a ``sublime,'', and right above an ``elegant??''. Penrose clearly wanted to find the right choice of words here, and must have settled on ``natural'' when the manuscript was typed.\footnote{Indeed, the typed manuscript, to be found in Box 19D of the Penrose Papers, says ``natural.''} Incidentally, Penrose uses the same word in the introduction of the paper when he first motivates the spinor approach:\footnote{\citet{Penrose:1960a}, p. 171.} 

\begin{quote}
A spinor formalism will be used instead of the usual tensor one, spinors appearing to fit in with general relativity in a remarkably natural way. This adds to a belief that spinors are basically simpler and perhaps more deep-rooted than tensors. 
\end{quote}

The second sentence here is crucial and would stay with Penrose for the rest of his life: the intuition that maybe the spinor formulation of general relativity is not just practically advantageous for certain purposes and to make certain derivations but that it is also in some sense \emph{deeper} than the tensor formulation in which GR was cast at its birth in 1915. 

This sentiment, this hope, comes through even more clearly and is made more precise in Penrose's Adams Prize essay of 1967:\footnote{\citet{Penrose:AdamsPrize}, p. i, for which he was awarded the Adams Prize of 1965-66. The essay was first published in its entirety as Chapter 28 of Penrose's Collected Papers, which came out in 2011. His very well-known 1967 \emph{Battele Rencontres} Lectures ``Structure of Space-Time'', \citet{Penrose:1967a}, were counted as the official write-up demanded by the regulations of the Adams Prize. Though the two texts overlap somewhat, they are remarkably different.}

\begin{quote}
	    There are three main ideas introduced here. In the first instance, van der Waerden two-component spinors are used for the description of space-time geometry, the essential point being that spinors represent a breakdown of tensors into more elementary parts. With spinors, it is null directions which are described most naturally: the particular null cone structure of (1+3)-dimensional space-time becomes built into the formalism at the outset. The second idea is to regard \textit{conformal} structure as being, for some purposes, more significant than the actual metric structure of space-time. 

\end{quote}

Later in the Adams Prize essay he puts it even more strongly:\footnote{\citet{Penrose:AdamsPrize}, p. 15 and p. 29.}

\begin{quote}
[T]he idea here [is] that spinors represent a breakdown of space-time into more elementary parts. [...] I am taking the view, therefore, that whereas the metric structure of space-time may, in some sense, be more fundamental than its continuity-differentiability structure, then also its spinor structure may be more fundamental than its metric structure.  
\end{quote}

Likewise, in his 1967 \emph{Battele Rencontres} Lectures, Penrose writes:\footnote{\citet{Penrose:1967a}, p. 143.}

\begin{quote}
What I propose to do here is to introduce a formalism for the description of space-time which makes its \emph{spinor} structure emerge as more basic even than its pseudo-Riemannian structure.'' 
\end{quote}

We still see a hesitation in some of these formulations; or maybe a hope rather than certainty that this way of dealing with GR that felt most \emph{natural} to Penrose in particular was actually the \emph{native} language of the theory, or even of the theory that still lay beyond, a theory that would bring quantum mechanics and general relativity together, or at least let them speak to each other without things getting lost in translation... a hope that the well-suitedness that spinors displayed in the context of GR were hints at something still laying below the surface.\footnote{Indeed, he is quite explicit about this in the two sentences that immediately follow the above statement from the Battelle lectures: ``In fact, the particular dimensionality and signature $(+,-,-,-)$ will have to be built in at the outset. Thus, if a modification of the present-day differentiable manifold picture of space-time were to emerge, which depended \emph{essentially} on the existence of such a spinor structure, then the dimension and signature of our space-time would be one of the consequences of the theory.'' See also \citet{Penrose:AdamsPrize}, p. 15.}

For as with a piece of metal, reforging a theory in a different form might change the very nature of that which is being forged. Indeed, one might read Penrose's sentences quoted above as expressing the belief that going from a tensor formulation to a spinor formulation of GR is not unlike melting an iron sword and reforging it as a steel sword... you have a sword before and after, but the steel version of the sword is both harder and more flexible than the iron version, arguably superior in every way.   

But it was not all about mathematical beauty, simplicity, naturalness and deep-rootedness. After having supplied a translation of GR from being expressed in tensor language to it being expressed in spinor language, Penrose is quick to show the practical and physical consequences of the mathematical simplifications. Let us now turn to \emph{how} Penrose reforges GR in its spinor form, and what he actually \emph{does} with the newly hardened sword in hand. For only then can we see what precisely he means with the statements that spinor structure is more ``fundamental'' than metric structure, and in what sense precisely he thought that ``spinors represent a breakdown of space-time into more elementary parts.''

\section{General Relativity in spinor form}\label{S:spinor arc} \label{S:spinor casting}

Penrose starts  by introducing a mathematical object that is effectively a universal translator between the tensor language and the spinor language, allowing one to find the spinor counterpart for any tensorial expression and vice versa. In \citet{Penrose:1960a}, p. 171, following \citet{InfeldvanderWaerden:1933}, he calls it a ``mixed quantity'' $\sigma_{\mu}^{A\dot{B}}$. For Greek letters are tensorial indices associated with the tangent space of the four-dimensional Lorentzian spacetime with a symmetric metric $\g$, but capital Latin letters are spinor indices associated with a two-dimensional complex spin space with a skew-symmetric metric $\epsilon^{AB}$. Dotted Latin indices refer to the complex conjugate spin space.\footnote{The manuscript to \citet{Penrose:1960a} uses dotted and undotted indices for these two types of indices but the printer could not handle dotted indices, and so Penrose agreed to replace dots with primes in the published version. I decided to use the (now much easier to typeset and to my mind better) original notation.}

The relationship between the spacetime metric $\g$ and the spin space metric $\epsilon^{AB}$ is then established by the mixed quantity  $\sigma_{\mu}^{A\dot{B}}$ thus:

\begin{equation}
    \sigma_\mu{}^{A}{}_{\dot{C}} \, \sigma_\nu{}^{B\dot{C}} + \sigma_\nu{}^{A}{}_{\dot{C}} \, \sigma_\mu{}^{B\dot{C}} = g_{\mu\nu} \, \epsilon^{AB} 
\label{E:mixed quantity}
\end{equation}

As Penrose notes in a footnote, ``for each of the four values of $\mu$,  $\sigma_{\mu}^{A\dot{B}}$ is a $(2 \times 2)$ Hermitian matrix.'' And indeed, $\sigma_{\mu}^{A\dot{B}}$ fulfils the same purpose as the god Hermes does in Greek mythology: just as Hermes facilitates communication and translation between the realm of the gods and the realm of mortals, $\sigma_{\mu}^{A\dot{B}}$ allows for communication via translation between the realm of complex valued two-spinors spinors and the realm of real-valued four-tensors.\footnote{I know of course that the term `Hermitian matrix' derives from Charles Hermite rather than from Hermes. But I could not resist the pun given how well this fits the role played by $\sigma_{\mu}^{A\dot{B}}$.} For via equation (\ref{E:mixed quantity}), we can translate a tensor of arbitrary rank $n$ into a spinor of rank $2n$, with each tensor index being translated into a pair of spinor indices consisting of one dotted and one undotted spinor index.

Once $\sigma_{\mu}^{A\dot{B}}$ is set up and operating thus, Penrose barely ever mentions it again --- the universal translator just quietly performs its task in the background, or rather its task is fulfilled once a full translation from the tensor to the spinor formulation of GR has been obtained.\footnote{Penrose downplays its role even more in the Adams Prize essay.} 

Interestingly, Penrose starts out his project of reformulating GR in terms of spinors by first translating the Faraday tensor $F_{\mu \nu}$  representing the electromagnetic field into spinor form. That Penrose does so is no coincidence. As he points out in the three-page write-up of his talk at the Royaumont conference, \citet{Penrose:1962a}:\footnote{Even though this short paper was published two years after the long write-up \citet{Penrose:1960a}, it was likely written substantially before the longer paper but after the conference itself, given the reference to Witten.} 

\begin{quote}
The analogies between the Maxwell and Einstein fields are brought out in a striking way by the spinor formalism.
\end{quote}

Indeed, as we shall see, in \citet{Penrose:1960a} this analogy provides the main arc of the paper, used with astounding fruitfulness and efficiency; and Penrose even finishes the paper with a table that provides a ``Summary of some of the results of this paper on the comparison between electromagnetic and gravitational fields in spinor form'' (see Figure 2 below). 

In providing the translation of the Faraday tensor $F_{\mu \nu}$ into spinor form, Penrose draws on a general correspondence between real \emph{skew-symmetric} second rank tensors and \emph{symmetric} fourth rank spinors.\footnote{In line with Figure 2, Penrose would use the correspondence also in the gravitational domain in what follows. On p. 172 of \citet{Penrose:1960a}, he speaks of the correspondence as between real skew-symmetric second rank tensors and symmetric second rank spinors, but the second `second' appears to be a typo. } Thus for the Faraday tensor $F_{\mu \nu}$  he obtains the spinor counterpart $F_{A\dot{B}C\dot{D}}$, which can be decomposed into second-rank spinors as follows:\footnote{Note that all spinors employed in the following, independent of their rank, are two-spinors, very much in contrast with Dirac's electron wave function, which is a four-spinor. The difference is the same as in the case of three-vectors vs. four-vectors: for a two-spinor, each spinor index runs from 0 to 1, for a four-spinor it runs from 0 to 3.}

\begin{equation}
    F_{A\dot{B}C\dot{D}} = \tfrac{1}{2}\left\{ \phi_{AC}\,\epsilon_{\dot{B}\dot{D}} + \epsilon_{AC}\,\bar\phi_{\dot{B}\dot{D}} \right\} \quad .
\label{E:Faraday spinor}
\end{equation}

Here, $\phi_{AB}$ is a uniquely defined symmetric second-rank two-spinor, which I shall 
call the \emph{Faraday spinor}, or \emph{the} electromagnetic spinor, and $\phi_{\dot{A}\dot{B}}$ is its complex 
conjugate.\footnote{It is true that strictly speaking it is $F_{A\dot{B}C\dot{D}}$ rather than $\phi_{AC}$ that is the spinor translation of the Faraday tensor $F_{\mu \nu}$; but Penrose's overall thrust is to use $\phi_{AC}$ as representative of the electromagnetic field governed by the spinor counterpart of the Maxwell equations, and so it is $\phi_{AC}$ that deserves this name.}  The Maxwell field equations  for an electromagnetic field (in the absence of a source) then 
become:\footnote{In the published paper the covariant derivative $\nabla$ is expressed as $\partial$. But upon the occasion of putting together his early papers for the 2011 Volume 1 of his Collected Works (where the paper is Chapter 12, starting on p. 370), Penrose notes in a short editorial remark that he ``regretted confusingly using the letter `$\partial$' for covariant derivative in this particular paper, rather than the more appropriate `$\nabla$'.'' As $\nabla$ has indeed become standard for the covariant derivative also in the spinor formulation, I will use this notation in the following.} 

\begin{equation}
\nabla^{A\dot{C}} \phi_{AB} = 0 \quad .
\label{E:Maxwell eqns in spinor form}
\end{equation}

In his endeavour to give a spinor formulation of GR, Penrose focuses on connecting the Riemann curvature tensor with the gravitational field rather than the metric or the affine connection, as had been the position favoured as recently as  Schr\"odinger's \citeyear{Schroedinger:1950} textbook.\footnote{Not to mention Einstein himself, who passionately opposed the idea of seeing a non-vanishing curvature tensor as the defining criterion for the presence of a gravitational field; see \citet{Lehmkuhl:equi} for details.} But the idea that gravitation simply \emph{is} curvature soon became so popular that it became one of the widespread tenets of the Renaissance of GR, most clearly enshrined in Synge's \citeyear{Synge:1960} textbook.

Penrose's project  is thus to first translate the Riemann curvature tensor into spinor form, as well as the Ricci tensor, Ricci scalar, and Weyl tensor that arise from the Riemann tensor, and then to use these to formulate the gravitational field equations in spinor form. 

The translation rules give the following spinor equivalent of the Riemann tensor $\riem$:\footnote{As Penrose himself notes in the paper, this decomposition had previously been obtained by Louis Witten, though he refers to  \citet{Witten:1959b} instead of to the earlier \citet{Witten:1959a} that first contains this result. In oral history interviews, Penrose remembered clearly that when he presented his spinor formulation of GR at the Royaumont conference, Felix Pirani pointed him, with some force, to the work done by Witten that he had not known about. Pirani clearly knew Witten's work well, for in the acknowledgements at the end of \citet{Witten:1959a}, Witten singles Pirani out for ``reading and commenting on the manuscript and ... for pointing out an error in an early version.''  However, both in the short write-up for the conference volume, and in the much more detailed paper submitted to Annals of Physics, \citet{Penrose:1960a}, Penrose goes to pains to give priority to Witten wherever possible. \label{F:Witten}}

\begin{multline}
    R_{A\dot{E}B\dot{F}C\dot{G}D\dot{H}} = \tfrac{1}{2}\Big\{ \chi_{ABCD}\,\epsilon_{\dot{E}\dot{F}}\epsilon_{\dot{G}\dot{H}} + \epsilon_{CD}\,\Phi_{AB\dot{G}\dot{H}}\,\epsilon_{\dot{E}\dot{F}}  
    \\ +\epsilon_{AB}\,\bar\Phi_{\dot{E}\dot{F}CD}\,\epsilon_{\dot{G}\dot{H}} + \epsilon_{AB}\epsilon_{CD}\,\bar\chi_{\dot{E}\dot{F}\dot{G}\dot{H}} \Big\} \quad .
\label{E:Riemann spinor}    
\end{multline}


He follows this equation with the statement ``The spinors $\chi_{ABCD}$ and $\Phi_{ABCD}$ are the uniquely defined curvature spinors.'' Using the symmetries of the Riemann tensor, Penrose obtains symmetries for the Riemann spinor, which then allows him to simplify the trace of the curvature spinor $\chi_{ABCD}$ to 

\begin{equation}
\chi_{ABC}{}^B = \lambda \epsilon_{AC}
\label{E:introduce lambda}
\end{equation}

\noindent where

\begin{equation}
	\lambda = \frac{1}{2} \chi_{AB}{}^{AB}
\label{E:lambda explicit}
\end{equation}

\noindent which is a real (rather than complex) number. 

In order to write down the Einstein equations in spinor form, he first needs to obtain the spinor equivalents of the Ricci tensor and the Ricci scalar. He gets the former from equations (\ref{E:Riemann spinor}), (\ref{E:introduce lambda}), and (\ref{E:lambda explicit}):

\begin{equation}
    R_{A\dot{C}B\dot{D}} = \tfrac{1}{2}\left\{ \chi_{EA}{}^{E}{}_{B}\,\epsilon_{\dot{C}\dot{D}} - 2\Phi_{AB\dot{C}\dot D} + \epsilon_{AB}\,\bar\chi_{\dot{F}\dot{C}}{}^{\dot{F}}{}_{\dot D} \right\} = \lambda\,\epsilon_{AB}\epsilon_{\dot{C}\dot{D}} - \Phi_{AB\dot{C}\dot D}
\label{E: Ricci spinor}
\end{equation} 

The symmetry of the spinor $\Phi_{AB\dot{C}\dot{D}}$ then allows Penrose to obtain the Ricci scalar as 

\begin{equation}
R = 4 \lambda,
\label{E: Ricci scalar}
\end{equation} 

\noindent which he takes as the reason to identify this $\lambda$ with the cosmological constant of GR in its tensorial form, thereby also absorbing the cosmological constant into the spinor equivalent of the Einstein tensor, defined as:

\begin{equation}
G_{A\dot{C}B\dot{D}} = - \lambda \epsilon_{AB} \epsilon_{\dot{C}\dot{D}} - \Phi_{AB\dot{C}\dot{D}} \quad .
\label{E: Einstein Spinor}
\end{equation}

The vacuum Einstein equations in tensor form are just the vanishing of the Einstein tensor. If the cosmological constant is assumed to vanish from the get-go, then the vacuum Einstein equations are simply given by 

\begin{equation}
\Phi_{AB\dot{C}\dot{D}} = 0  \quad .
\label{E:Einstein equations spinor form}
\end{equation}

This now justifies calling $\Phi_{AB\dot{C}\dot{D}}$ the \emph{Ricci curvature spinor}, for via equation (\ref{E:Einstein equations spinor form}) it truly plays the role of the Ricci tensor in GR's standard tensorial form.\footnote{Strictly speaking, the Ricci spinor corresponds to the trace-free part of the Ricci tensor, i.e. to $R_{\mu \nu} - \frac{1}{4} g_{\mu \nu} R$; but it functionally takes over the role of the Ricci tensor as the mathematical object that has to vanish in order for the vacuum Einstein equations to hold (with a vanishing cosmological constant), and as the core representative of Ricci curvature.} Looking back to the decomposition of the Riemann spinor (\ref{E:Riemann spinor}) into parts determined  by the two curvature spinors $\Phi_{AB\dot{C}\dot{D}}$ and $\chi_{ABCD}$, we now have identified the former as the new mathematical representative for \emph{Ricci curvature}. 

Allowing for the presence of matter and/or the non-vanishing of the cosmological constant $\lambda$, Penrose now turns to the second curvature spinor from the decomposition of the Riemann spinor (\ref{E:Riemann spinor}), namely $\chi_{ABCD}$. Having just marvelled at the the result that $\chi_{ABCD}$ is completely symmetric in all its indices if the cosmological constant vanishes, he writes:

\begin{quote}
If a cosmological term (or matter) is present, we can write 

\begin{equation}
\chi_{ABCD} = \psi_{ABCD} + \frac{\lambda}{3} (\epsilon_{AC} \epsilon_{BD} + \epsilon_{AD} \epsilon_{BC})
\label{E:Weyl spinor}
\end{equation}

and then $\psi_{ABCD}$ will be totally symmetric even if $\lambda \neq 0$. The spinor $\psi_{ABCD}$ defined by [\ref{E:Weyl spinor}] will be called the \emph{gravitational} spinor (even in cases where $\Phi_{AB\dot{C}\dot{D}} \neq 0$). It corresponds uniquely to Weyl's conformal tensor $C_{\mu \nu \rho \sigma}$. 

\end{quote}

Note that while the two spinors making up the decomposition of the Riemann spinor, $\Phi_{AB\dot{C}\dot{D}}$ and $\chi_{ABCD}$, were introduced as \emph{curvature} spinors, it is the Weyl spinor $\psi_{ABCD}$ for which Penrose reserves the name \emph{the gravitational spinor}. He even goes out of his way to point out that even if the Ricci spinor $\Phi_{AB\dot{C}\dot{D}}$ does not vanish, he will still reserve the name `gravitational spinor' for $\psi_{ABCD}$. If this seems surprising, think of the Schwarzschild solution to the Einstein field equations describing the exterior gravitational field of a star (or a black hole). Outside of the star, the Ricci spinor vanishes but the Weyl spinor does not; it can be taken as the signifier of the presence of a gravitational field. Relatedly, Penrose takes the non-vanishing of the Ricci spinor (as in the interior of a star) as the signifier for the presence of matter; more on this below.\footnote{One could make the same moves with regard to the Ricci tensor and the Weyl tensor in GR's standard tensorial formulation. For a detailed argument to this effect see \citet{Geo-opticalpaper}, p. 15 and p. 17.}

I already pointed out above how in the manuscript of the paper Penrose weighs whether he should use the word `elegant', `sublime', `simple', or `natural' to describe the result that the curvature spinor  $\chi_{ABCD}$ and thus the gravitational (or Weyl) spinor $\psi_{ABCD}$  is completely symmetric in all its indices, very much in contrast to the Weyl \emph{tensor}. In the editorial note added to the paper in his Collected Works fifty years later, one can still feel the echo of wonder he felt when he writes:\footnote{\citet{Penrose:CW1}, p. 369.}

\begin{quote}
The beautiful complete symmetry of the `gravitational spinor' $\psi_{ABCD}$, and its attendant properties, was mainly what enticed me irrevocably into the subject of general relativity.  
\end{quote}   

It also clearly enticed him to think of GR primarily in terms of its spinor form. Indeed, in oral history interviews Penrose has emphasised that whatever he did in GR, he \emph{always} preferred working on it in its spinor formulation, and he only ever translated his results into the tensor formulation, or even the Newman-Penrose formulation that uses both tetrads and spinors, to communicate with his colleagues who felt more at home with tensors and/or tetrads. 

As the naming already suggests, in his further work, Penrose tends to identify the  gravitational (or Weyl) spinor $\psi_{ABCD}$  with the gravitational field in and of itself, and the Ricci spinor $\Phi_{AB\dot{C}\dot{D}}$ with matter. Indeed, given the equality of Ricci curvature, via the Einstein tensor $R_{\mu \nu} - \frac{1}{2} g_{\mu \nu} R$, with the energy-momentum tensor $T_{\mu \nu}$ in the standard formulation of GR, here too one could well think of Ricci curvature as representing matter, or even as defining the matter content of spacetime. Indeed, \citet{Schroedinger:1950}, which Penrose credits as one of his favourite GR books and possibly the first he ever read, writes on p. 99 (his emphasis): 

\begin{quote}
This shows us that we must certainly not regard [the Ricci tensor] $R_{ik}$ as the matter tensor, but [the Einstein tensor] $R_{ik} - \frac{1}{2} g_{ik} R$. [...] Thus in places where there is matter we shall have to put $-(R_{ik} - \frac{1}{2} g_{ik} R) = T_{ik}$. I would rather you did not regard these equations as field equations, but as a definition of $T_{ik}$, the matter tensor. Just in the same way as Laplace's equation $div E = \rho$ (or $\nabla^2 V = - 4 \pi \rho$) says nothing but: wherever the divergence of $E$ is \emph{not} zero we say there is a charge and call $div E$ the density of charge. Charge does not \emph{cause} the electric vector to have a non-vanishing divergence, it \emph{is} this non-vanishing divergence. In the same way, matter does not \emph{cause} the geometric quantity which forms the first member of the above equation to be different from zero, it \emph{is} this non-vanishing tensor, it is described \emph{by it}.
\end{quote}

Note that, like Penrose in his first paper of GR, Schr\"odinger uses the comparison to electromagnetic equations to interpret gravitational equations. 

Penrose regularly takes non-vanishing Ricci curvature as the sufficient condition for the presence of matter in the years to come,\footnote{This condition can be fulfilled via a non-vanishing Einstein tensor or even via a non-vanishing Ricci tensor in itself; if a non-vanishing Ricci tensor is taken as sufficient, then the matter fields in question move on null geodesics, as in the case of the electromagnetic field (if one were to take this as a property of \emph{all} matter fields, one would obtain the theory Einstein presented in his second paper of November 1915 before reaching what we now call the Einstein field equations in his fourth November 1915 paper; see \emph{Lehmkuhl:forthOUP} for details). However, even the Einstein tensor consists of two Ricci terms, so it, too, can be taken as a representative of Ricci curvature.} for example when in his celebrated singularity theorem paper, \citet{Penrose:1965d}, he calls the condition $(-R_{\mu \nu} + \frac{1}{2} R g_{\mu \nu} - \lambda g_{\mu \nu}) t^\mu t^\nu \geq 0$ (where $t^\mu$ is an arbitrary time-like vector) the condition for ``non-negativeness of local energy''. This paper, concerned with the gravitational collapse of stars, never introduces the energy-momentum tensor $T_{\mu \nu}$, and instead takes non-vanishing Ricci curvature in a given region of spacetime as the defining property for the presence of matter in that spacetime region.\footnote{In \citet{Lehmkuhl:2025a}, I have argued that in \citet{Penrose:1965d}, Penrose took the geodesic incompleteness of a spacetime manifold as an \emph{indicator} for the presence of a `physical' singularity, where a necessary condition for the latter is that it is at least semi-localisable. Being an indicator is meant to be weaker than being a sufficient condition, something that makes in plausible that that which it indicates is there but does not guarantee it. In contrast, it seems clear that Penrose consistently took the non-vanishing of the Ricci or Einstein tensor in a spacetime region as a sufficient condition for the presence of matter in that region.} 

This may also be the reason why in the spinor paper of 1960, after introducing the vacuum Einstein equations (\ref{E:Einstein equations spinor form}) governed by the Ricci spinor and then the equations defining \emph{the} gravitational spinor $\psi_{ABCD}$, eqn. (\ref{E:Weyl spinor}), Penrose does \emph{not} introduce a counterpart for the `full' Einstein equations $R_{\mu \nu} - \frac{1}{2} g_{\mu \nu} R = \kappa \T$. Instead, he immediately explores the dynamics of the mathematical object he sees as governing the dynamics of the gravitational field in and of itself. 

From the previously derived spinor equivalent of the Bianchi equations and assuming for the time being that the Ricci spinor (and thus matter) vanishes, he derives quickly that

\begin{equation}
\nabla^{D\dot{E}} \psi_{ABCD} = 0 \quad .
\label{E:Weyl spinor field equations}
\end{equation}

It is these equations that Penrose sees as the gravitational counterpart of the vacuum Maxwell equations (\ref{E:Maxwell eqns in spinor form}) --- these are the gravitational field equation proper, \emph{not} the Einstein equations.\footnote{This does have a counterpart in the standard tensorial formulation of GR. For substituting the definition of the Weyl tensor into the second Bianchi identity gives an equation of how the presence of Ricci curvature constrains the divergence of the Weyl tensor. In the case of vacuum spacetimes, for which the Ricci tensor vanishes, this divergence equation takes on the form $\nabla^{\mu} C_{\mu \nu \alpha \beta} = 0$. This is the tensorial counterpart of eqn. (\ref{E:Weyl spinor field equations}), and it too can be interpreted as the propagation equation of the gravitational field. For a more detailed derivation and interpretation see \citet{Geo-opticalpaper}, p. 15 and 17. However, note that the symmetry properties of the Weyl tensor appearing in this equation are very different from those of the Faraday tensor in the Maxwell equations, and the comparison to the equations of motion of spin zero and spin one fields as described in the main text below would be much harder to make.} Note how entirely structurally similar the electromagnetic field equations (\ref{E:Maxwell eqns in spinor form}) and the gravitational field equations (\ref{E:Weyl spinor field equations}) are. Indeed, Penrose notes immediately that the latter have the ``suggestive appearance of being formally identical with a spinor equation for a zero rest-mass particle of spin 2''\footnote{\citet{Penrose:1960a}, p. 178.}; while of course the former are formally identical with a spinor equation for a zero rest-mass particle of spin 1. Again, upon defining the spinor equivalent of the energy-momentum tensor of the electromagnetic field defined in terms of the Faraday spinor $\phi_{AC}$, and the spinor equivalent of the Bel-Robinson tensor defined in terms of the Weyl spinor $\psi_{ABCD}$, he again notes their ``striking resemblance.''\footnote{\citet{Penrose:1960a}, p. 179.}

But Penrose also does not shy away from pointing out the differences between the electromagnetic and the gravitational field equations, especially when it comes to their respective wave equations and the differences arising from the linearity of the electromagnetic field and the non-linearity of the gravitational field.

This brings us to the end of a rough-and-ready account of Penrose's spinor formulation of GR. Let us now look at how he puts it to use.

\section{The advantages of GR in its spinor form}\label{S:spinor advantages}

I have already hinted at three major advantages that Penrose saw in the spinor form of GR compared to its established tensor form. The first advantage he saw is that spinors held the promise of being more ``deep-rooted,'' more ``simple,'' more ``basic,'' in the sense of being more fundamental, than tensors. In 1960, this might well have been more an instinct than a certainty, and even in his Adams Prize essay six years later he expressed this more as a possibility, linked partly to GR itself and partly to a successor of GR not yet found. The second advantage Penrose saw is that spinors are much more strongly connected to conformal structure than to metric structure, and it had been clear since \citet{Weyl:1921a} that conformal structure is more fundamental (or at least less demanding) than metric structure.\footnote{One way to think about the relationship is that if space or spacetime is endowed with conformal structure then it is endowed with an equivalence class of metric tensors while it being endowed with a metric structure means that it is endowed with a unique metric tensor. Having conformal structure means that angles and shapes are invariant whereas having metric structure means that on top of that lengths and distances are invariant as well. For a spacetime to have light-cone or null structure, conformal structure is sufficient.} The third advantage was that it brought out the similarities between electromagnetic and gravitational fields. 

Just as the second advantage is linked to the third, the third advantage may be seen as linked to the second, since the Maxwell equations are conformally invariant and even in a tensor formulation need only conformal rather than metric structure to be defined, which in turn is linked to light moving on null geodesics.\footnote{Penrose did not yet know about the conformal invariance of the Maxwell equations when he wrote his 1960 paper. In oral history interviews with the author, he credited Engelbert Sch\"ucking with telling him about this property of the Maxwell equations while they shared an office at the University of Syracuse in the academic year 1962-1963. This property of the Maxwell equations in turn was crucial for the development of what came to be known as conformal diagrams, or Penrose diagrams. The first article on this was \citet{Penrose:1962b}.}

All three advantages come together in how Penrose first \emph{uses} the spinor form of GR to derive new consequences on the one hand, and also to rederive and refine already obtained consequences in a much simpler way than would have been possible in the tensor formalism. We will see how this brings to the fore a fourth advantage so far only hinted at, namely that the complex nature of Penrose's two-component spinors gives access to theorems from complex analysis that are unavailable in GR's standard formulation of real-valued tensors. We shall see how Penrose uses this toolbox with astounding effectiveness. To this, I now turn. 

\section{Using GR in its spinor form}\label{S:spinor using} 

At the beginning of the fourth Section of the 1960 spinor paper, Penrose gears up to put both the similarity between electromagnetic and gravitational fields, and the connection between spinors and light-cone structure (or null structure, or conformal structure), to use. 

\citet{Synge:1956} had shown that the electromagnetic field determines two principal null directions at each point of spacetime, i.e. two directions along the light cone. \citet{Pirani:1957} had connected Synge's related concept of an observer ``following the field'' with Petrov's \citeyear{Petrov:1954} classification of solutions to the vacuum field equations. \citet{Ben-Porath:forth} describes Pirani's path leading up to this point, connected in turn to the different forms that the Weyl tensor could take. Pirani used this to lay the foundations of an ``Invariant {F}ormulation of {G}ravitational {R}adiation {T}heory,'' as his paper is titled, distinguishing between three types of vacuum spacetimes, three so-called Petrov types of spacetimes. 

Penrose now brought all of this together from the viewpoint of the spinor formulation. He rederives Petrov's classification and refines it by distinguishing six rather than three Petrov types, using them to a.) give a classification of types of gravitational waves; and b.) derive new properties of plane gravitational waves in particular.\footnote{I will only touch on this second point and will leave a more detailed investigation of this to a future paper.} At each juncture, he exploits the similarities between the Faraday spinor of electromagnetism and the Weyl spinor of gravitational theory, including the fact that they are both fully symmetric in all their respective indices. 

Penrose starts by noting that any null vector $x^\mu$, i.e. any direction along a given light cone, corresponds to a two-spinor $x^{A\dot{B}}$ that is itself the product of a dotted with an undotted spinor, i.e.\footnote{The printed paper also uses this language even though Penrose had been forced to replace dots by primes by the publisher, as described above --- he must have forgotten to change the wording in this part of the manuscript.} 

\begin{equation}
x^\mu  \Longleftrightarrow x^{A\dot{B}} = \eta^{A} \theta^{\dot{B}}
\label{E:Null vector to spinor}
\end{equation}

He then points out that the fact that the components of the null vector $x^\mu$ are real numbers implies that $\theta^{\dot{B}}$ is a multiple of $\bar{\eta}^{\dot{B}}$. Indeed, this is the core mathematical fact that would fuel his subsequent derivations:\footnote{\citet{Penrose:1960a}, p. 180-181.}

\begin{quote}
Any direction along the light cone therefore corresponds uniquely to a one-index spinor ray (set of spinors proportional to a given spinor).  
\end{quote}

In itself, this does not seem to have anything to do with the Weyl tensor. But it is precisely this point, Penrose emphasised in oral history interviews, that gave a deeper meaning to the unexpected symmetry of the Weyl spinor noted above --- in contrast to the Weyl tensor. For the crucial difference is that while the components of the Weyl tensor are real numbers, the components of the Weyl spinor are complex numbers. This gives the spinor formulation of GR access to theorems from complex analysis and algebra that are not accessible when working with GR in its standard tensor formulation. In particular, it gives access to Gauss' fundamental theorem of algebra, which can be stated as the theorem that the field of complex numbers is algebraically closed. Penrose realised that together the symmetry and complexity of Weyl spinor allowed him to use Gauss' fundamental theorem of algebra to prove that a decomposition of the Weyl spinor $\psi_{ABCD}$ into a symmetrized product of one-index spinors both exists and is unique:\footnote{A detailed proof for a spinor of arbitrary  rank can be found in \citet{PenroseRindler1984}, p. 162.}

\begin{equation}
\psi_{ABCD} = \alpha_{(A} \beta_{B} \gamma_{C} \delta_{D)} \quad .
\label{E:Decomposition_of_Weyl_spinor}
\end{equation}

\noindent A similar decomposition exists for the Faraday spinor:

\begin{equation}
\phi_{AB} = \eta_{(A} \theta_{B)}  \quad .
\label{E:Decomposition_of_Faraday_spinor}
\end{equation}

Now, as noted before, each one-index spinor ray corresponds uniquely to a null vector and thus to a direction along the light cone. Thus, the decomposition (\ref{E:Decomposition_of_Weyl_spinor}) of the Weyl spinor  gives us four directions along the light cone, while the decomposition (\ref{E:Decomposition_of_Faraday_spinor}) of the Faraday spinor  gives us two such directions, which Penrose terms \emph{principal null directions}. Having these in hand, Penrose can show that the class of vacuum spacetimes can be partitioned into six types, depending on whether the principal null directions defined in terms of the four first rank spinors from the decomposition (\ref{E:Decomposition_of_Weyl_spinor}) do or do not align. 

\citet{Petrov:1954} had used a complicated space of eigen-bivectors of the Riemann tensor to show that the class of vacuum solutions to the Einstein equations is partitioned into three types.\footnote{Strictly speaking, Petrov had shown that the space of Einstein spaces, i.e. the space of pseudo-Riemannian spaces for which $R_{\mu \nu} - \lambda g_{\mu \nu} = 0$, can be partitioned into three classes; he did not explicitly link this to the Einstein field equations, this was left to Pirani.} \citet{Pirani:1957} called them Petrov type I, Petrov type II, and Petrov type III. This classification of vacuum spacetimes was absolutely central for many new results during the renaissance period. Among other results, it allowed the proof of the Goldberg-Sachs theorem, which in turn was instrumental in Kerr's derivation of the solution named after him which is now widely believed to describe the exterior gravitational field of rotating black holes --- and the current consensus is that \emph{all} black holes in our universe rotate.\footnote{See \citet{GoldbergSachs:1962}, \citet{Kerr:1963a}, and \citet{Israel:1987a}.} 

Now while Petrov's derivation of the classification of vacuum spacetimes is long, difficult and impressive, Penrose's rederivation using the spinor form of GR can be done in a few lines. And it naturally leads to a refinement in that it shows without effort that Petrov's three types have three further subtypes, so that one should distinguish between six types of vacuum spacetimes. They are distinguished in Figure 1, which can be found on p. 189 of \citet{Penrose:1960a}, a diagram that for far into the 1980s was called a `Penrose diagram', until that name was transferred to Penrose's later invention of compactified conformal diagrams.

\begin{figure}
\begin{center}
\includegraphics[width=10truecm]{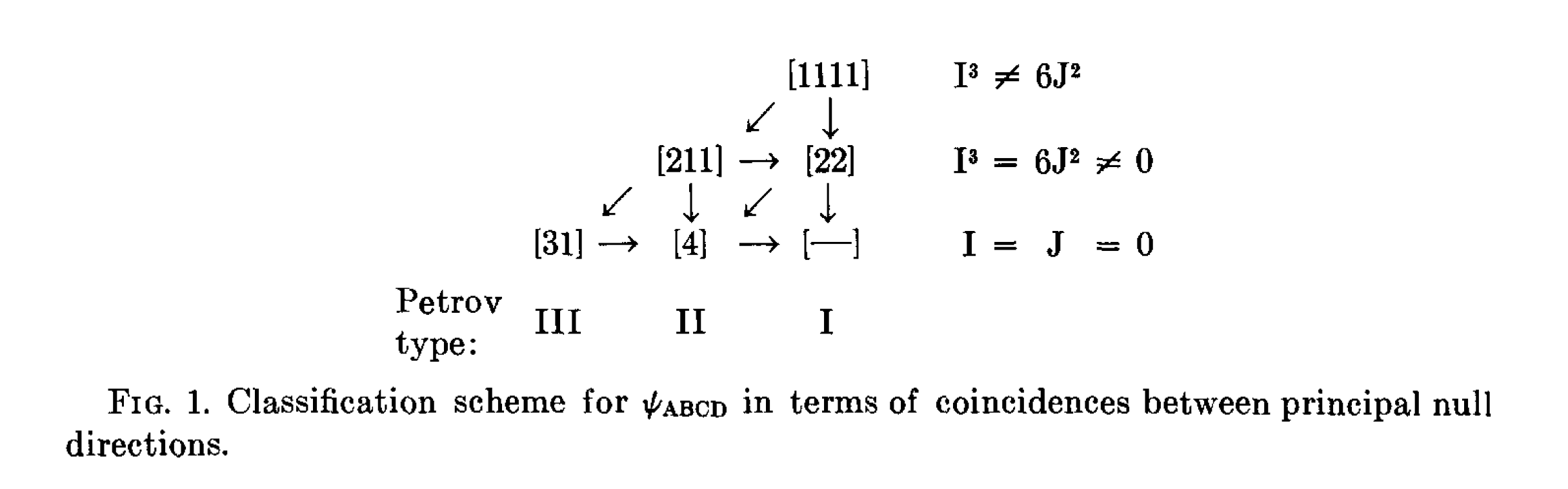}
\end{center}
\end{figure}

The spacetime class $[1111]$ is given if all four principal null directions corresponding to the four one-spinors into which the Weyl spinor had been decomposed are distinct, i.e. \emph{not} aligned. The spacetime class $[211]$ corresponds to two of them coinciding, $[22]$ to when they coincide in pairs, $[31]$ to when three of them coincide, and  $[4]$ to when all of them coincide, and $[-]$ to when they are undefined. As the figure above shows, the spacetime classes $[1111]$, $[22]$, and $[-]$ are Petrov type I, $[211]$ and $[4]$ are Petrov type II, and $[31]$ is the lonely Petrov type III. 

In what then follows, Penrose makes the first major advances in distinguishing between different types of gravitational radiation corresponding to different spacetime classes, in particular in distinguishing between ``pure gravitational radiation,'' in analogy to a null electromagnetic field, and non-pure gravitational radiation. He then uses the spinor form to rederive the different types of gravitational radiation found in \citet{BondiPiraniRobinson:1959}, including plane gravitational waves, sinusoidal waves, gravitational pulses, and sandwich waves, and finally combined gravitational-electromagnetic waves.\footnote{I have not discussed the part of the final section of the paper, in which Penrose uses the spinor formulation to give a coordinate-free method of finding, in principle, any analytic solution of Einstein's equations.

For now, note Penrose's pitch of his method in \citet{Penrose:1960a}, p. 198: ``An advantage of a method such as this for obtaining spaces satisfying Einstein's equations  is that the usual problem of deciding an effect is real or merely due to a bad choice of coordinates simply does not arise.'' This way of thinking would become incredibly influential, and is further generalised when Penrose introduces the abstract index notation in \citet{penrose-struc-st}.}  

In the years that followed, Penrose diagrams (in the sense of Figure 1) and his six-fold characterisation of types of spacetimes would play a major role in the emerging GR community's scrutinising of the concept of gravitational radiation, and in deriving and interpreting the so-called peeling theorem.\footnote{I will have to leave the details of all this to a future paper.}  

Penrose finishes his first paper on GR by giving a table summarising the comparison between electromagnetic and gravitational fields in spinor form, Table 1. We see here in detail both the structural similarities and the differences between electromagnetic and gravitational fields. The electromagnetic field is represented by a second rank spinor, the gravitational field by a spinor of rank 4. The equations governing them correspond to the vanishing of the covariant derivate of either field. Both define principal null directions along the light cone, the electromagnetic field two and the gravitational field four, and plane wave solutions for either field are structurally similar.

\begin{figure}
\begin{center}
\includegraphics[width=10truecm]{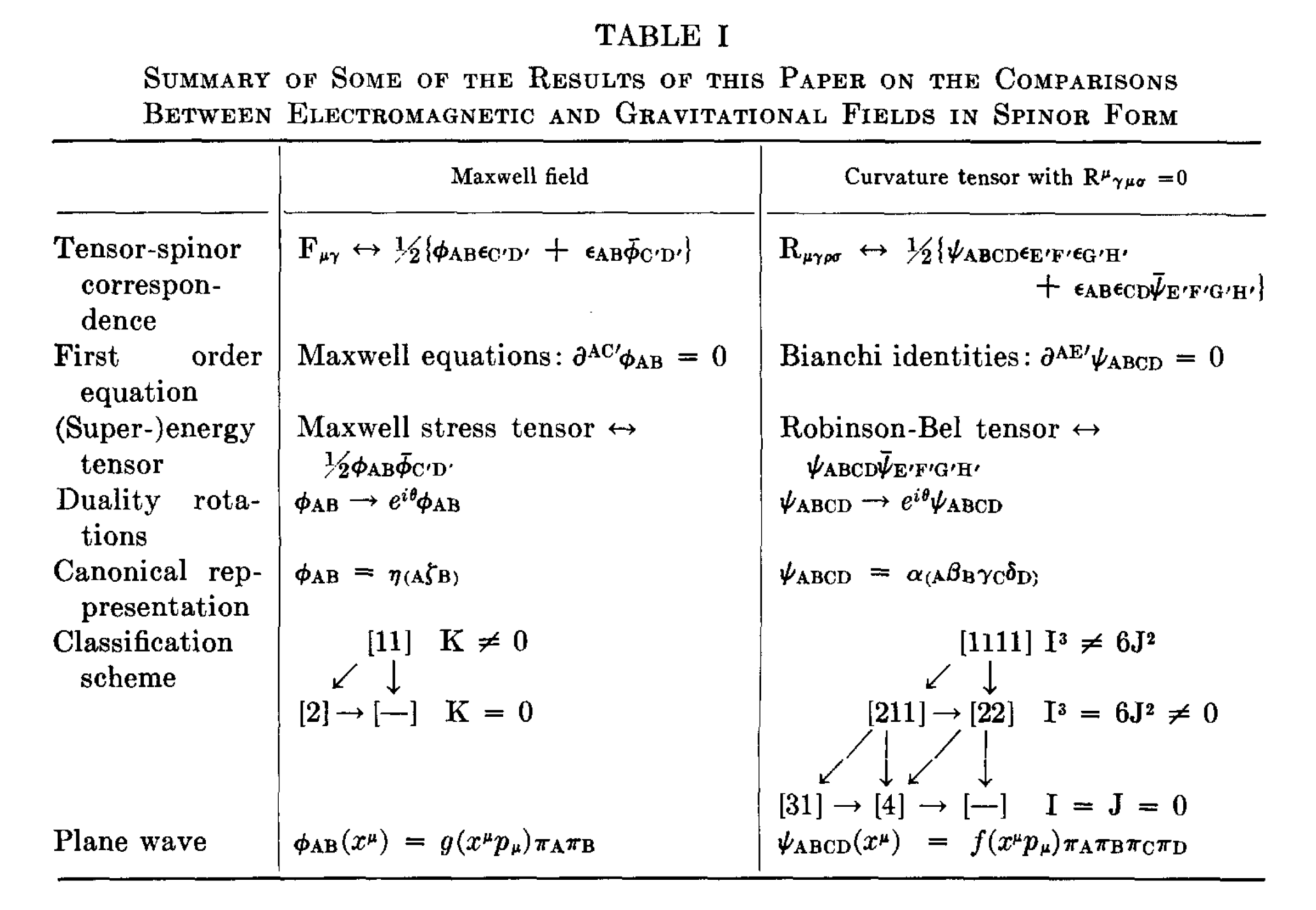}
\end{center}
\end{figure}

So much by way of summarising what the second half of Penrose's spinor paper did, using the reforged sword to astounding effect.

Soon after the spinor paper, Penrose deployed its methods to make another significant advance in the understanding of GR,  although one which ironically --- and perhaps sadly for his new Princeton host John Wheeler --- undermined a cherished research programme of his. Just a few weeks after submitting the spinor paper he moved to Princeton for his first postdoc in Wheeler's group, eagerly awaited by those who had attended his talk in Royaumont just two months earlier, John Wheeler and Charles Misner in particular. Little did they know that the spinor formulation of GR, in Penrose's hand, held the key to destroying the project on which they had worked for fifteen years: geometrodynamics in its original form, conceived of as an ``already unified field theory'' that treated of both gravity and electromagnetism in entirely geometric, indeed in spacetime curvature terms... the idea being that spacetime curvature is the only fundamental thing and that everything else in existence was derivative of spacetime curvature. They would soon have to abandon that dream, just when the philosophical community became excited about this new way of spelling out a new and concrete version of monism, or super-substantivalism, shaken by a devastating counterexample found by Penrose soon after his arrival in Princeton.\footnote{See \citet{Lehmkuhl2016:Super-Substantivalism} for some details of the philosophical position of super-substantivalism in general, and the position corresponding to Wheeler's and Misner's work in particular. Recent work with the Penrose papers as well as oral history interviews with Penrose have finally cleared up what Penrose's mysterious counterexample to Wheeler's project, referred to both in \citet{stachel1972rise} and \citet{misner1972some} without any details, really was. The details of this and the surrounding historical development will be published in a separate paper.}

\section{Summary and Conclusion}

At the end of his first GR paper Penrose had achieved a great deal, based on his own ideas about what was truly fundamental. We have witnessed how he first reforged GR in terms of spinors, then identified the Faraday spinor $\phi_{AB}$ with the electromagnetic field and the Weyl spinor $\psi_{ABCD}$ with the gravitational field. Making use of a theorem from complex algebra that would have been unaccessible in the standard tensor formulation of GR, Penrose found that each of them are uniquely determined in terms of spinors of rank 1, two for the electromagnetic field and four for the gravitational field. It is in this way that we can understand his statements from the introduction of the 1960 paper and the 1966 Adams Prize essay, about spinors possibly being more ``deep-rooted'', more ``fundamental'' than tensors and the metric tensor in particular
For Penrose had found not only that all of GR can be reforged in spinor terms, but also that if one does so both the representative of the gravitational field and that of the electromagnetic field can be seen as composed of the simplest possible mathematical objects, rank 1 spinors. Not only that:  these most fundamental spinors are intimately linked to the light cone structure of spacetime, defining principal directions along the light cone. It must have felt like looking up at the sky and finding the axes around which the whole universe rotates. 	

\section*{Acknowledgements}

I am very grateful to Jeremy Butterfield and Christian R\"oken for particularly careful reading of an earlier version of the paper that left multiple helpful comments on every page, as well as to Harvey Brown, Gal Ben-Porath, Bernadette Lessel, Kartik Tiwari, Henrique Gomez, and Maria N\o{}rgaard for reading earlier versions of this paper and for their  comments and recommendations, and to the audience at the conferences ``Penrose@95'' at the University of Oxford and ``The philosophy of conformal cyclic cosmology'' at the University of Geneva for wonderful discussions. I am also grateful to All Souls College, University of Oxford, for hosting me while this paper was written. Most of all, I am grateful to Sir Roger Penrose himself, for many enlightening discussions and sharing of his memories with me --- and for still being as curious and passionate about physics as one could possibly be. 

Finally, I gratefully acknowledge funding from the European Research Council, Grant 101088528 COGY, as well as from the Volkswagen Foundation.

\end{document}